\documentclass[
 reprint,
 amsmath,amssymb,
 aps,
]{revtex4-2}

\usepackage{graphicx}
\usepackage{dcolumn}
\usepackage{bm}
\usepackage{xstring}
\usepackage{mathrsfs}
\usepackage{xcolor}
\usepackage{soul}

\DeclareMathAlphabet{\mathbfsf}{\encodingdefault}{\sfdefault}{bx}{sl}
\renewcommand{\Vec}[1]{\bm{#1}}
\def\Tens#1{\IfSubStr{ABCDEFGHIJKLMNOPQRSTUVWXYZabcdefghijklmnopqrstuvwxyz}{#1}{\mathbfsf{#1}}{\bm{#1}}}

\newcommand{\figrefp}[2]{Fig.\,\ref{#1}\,(#2)}
\newcommand{\Figrefp}[2]{Figure\,\ref{#1}\,(#2)}
\newcommand{\Figrefps}[3]{Figures\,\ref{#1}\,(#2) and (#3)}
\newcommand{\figrefps}[3]{Fig.\,\ref{#1}\,(#2) and (#3)}

\begin{document}

\preprint{APS/123-QED}

\title{Coupled Odd Viscosity and Edge Flows Drive Phase Separation in Active Spinner Mixtures}

\author{Yu \surname{Ding}$^{1,2,\dag}$}
\author{Huan \surname{Liang}$^{1,2,\dag}$}
\author{Qing \surname{Yang}$^{3}$}
\author{Peng \surname{Liu}$^{4}$}
\author{Zhiyuan \surname{Zhao}$^{5,\ast}$}
\author{Fangfu \surname{Ye}$^{1,2,6,\ast}$}
\author{Mingcheng \surname{Yang}$^{1,2}$}

\email{zhaozhiyuan@zust.edu.cn}
\email{fye@iphy.ac.cn}
\email{mcyang@iphy.ac.cn}

\affiliation{
$^1$Beijing National Laboratory for Condensed Matter Physics and Laboratory of Soft Matter Physics, Institute of Physics, Chinese Academy of Sciences, Beijing 100190, China}
\affiliation{
$^2$School of Physical Sciences, University of Chinese Academy of Sciences, Beijing 100049, China}
\affiliation{
$^3$Department of Physics, Wenzhou University, Wenzhou, Zhejiang 325035, China}
\affiliation{
$^4$School of Physics, Beijing Institute of Technology, Beijing 100081, China}
\affiliation{
$^5$Department of Physics, Zhejiang University of Science and Technology, Hangzhou, Zhejiang 310023, China}
\affiliation{
$^6$Wenzhou Institute, University of Chinese Academy of Sciences, Wenzhou, Zhejiang 325000, China}

\date{\today}


\begin{abstract}
Mixture of oppositely rotating spinners undergo phase separation as active torque and spinner density increase, but its microscopic mechanisms still remain unclear. 
Here, we computationally study the mechanisms of phase separation in thermally fluctuating mixtures of oppositely driven spinners, which interact solely through radial repulsion and tangential contact friction.
When temperature decreases, odd viscosity coupled with spontaneous edge flow plays an essential role in driving the transition from a uniform mixture to two phase-separated states, characterized by labyrinthine patterns and rotating clusters.
Our results first reveal and quantify two effective attractions between like spinners, arising from chiral bath-emerged edge flows and compression of surrounding bath particles during pairwise co-rotation.
More significantly, we demonstrate that the transition between the two phase-separated states is governed by a self-shearing-induced instability in stripe-ordered active spinner fluids.
\end{abstract}

\maketitle



\section{\label{sec:introduction}Introduction}


Phase separation is widespread in multicomponent systems. 
In equilibrium systems, it typically arises from a competition between entropy, which promotes mixing, and interparticle attractions, which can favor demixing~\cite{noro2000extended}. 
In contrast, active systems composed of particles with different motilities exhibit fundamentally distinct phase separation mechanisms~\cite{cates2015motility}. 
For instance, mixtures of purely repulsive active Brownian and passive particles undergo motility-induced phase separation, driven by differences in the particle motility rather than equilibrium thermodynamics~\cite{stenhammar2015activity}. 
In a binary mixture of self-propelled Janus colloids undergoing circular motion with a phase difference of $\pi$, collisions between unlike particles give rise to both effective attractions between like particles and random agitation, with the latter playing the role of thermal fluctuations. 
Decreasing the orbital radius reduces the effective temperature, thereby favoring phase separation with equilibrium-like critical behavior~\cite{han2017effective}.


Beyond translational self-propulsion, active particles can also be driven by sustained self-rotation, enabling a distinct route to collective organization~\cite{liebchen2022chiral}.
This is especially relevant in binary mixtures of clockwise (CW) and counterclockwise (CCW) active spinners, which can spontaneously separate into domains enriched in particles of the same chirality~\cite{nguyen2014emergent, yeo2015collective, spellings2015shape, mcneill2023three}. 
Simulations of gear-shaped spinners have demonstrated that contact interactions alone can induce separation, even in the absence of hydrodynamic interactions~\cite{nguyen2014emergent}.
Such a phenomenon has been realized experimentally using ensembles of rotating microrobots~\cite{scholz2018rotating, scholz2021surfactants}.
When hydrodynamic interactions are included, phase separation persists, but the collective dynamics exhibit novel features such as gas-like behavior at low densities and arrested coarsening~\cite{yeo2015collective, yeo2016dynamics, hrishikesh2022phase}. 
Continuum models have also captured the segregation and coarsening of oppositely rotating spinners by coupling the local composition field to rotation-induced fluid flows~\cite{sabrina2015coarsening,reeves2021emergence}.


Despite these advances, the underlying microscopic mechanisms of the spontaneous phase separation in spinner mixtures remain poorly understood.
Sustained spinning breaks time-reversal and parity symmetry and can generate chiral mechanical responses including odd viscosity~\cite{banerjee2017odd,fruchart2023odd}.
Although odd-viscous stresses have been implicated in phase separation of externally sheared single-component spinner fluids~\cite{zhao2021emergent,ding2024odd}, their role in selecting and stabilizing different domain morphologies in spinner mixtures remains unclear.
A critical open question is how purely repulsive particles develop effective attractions between like-spinning neighbors and how these interactions shape domain organization.


\begin{figure*}[tb]
\includegraphics[width=0.98\textwidth]{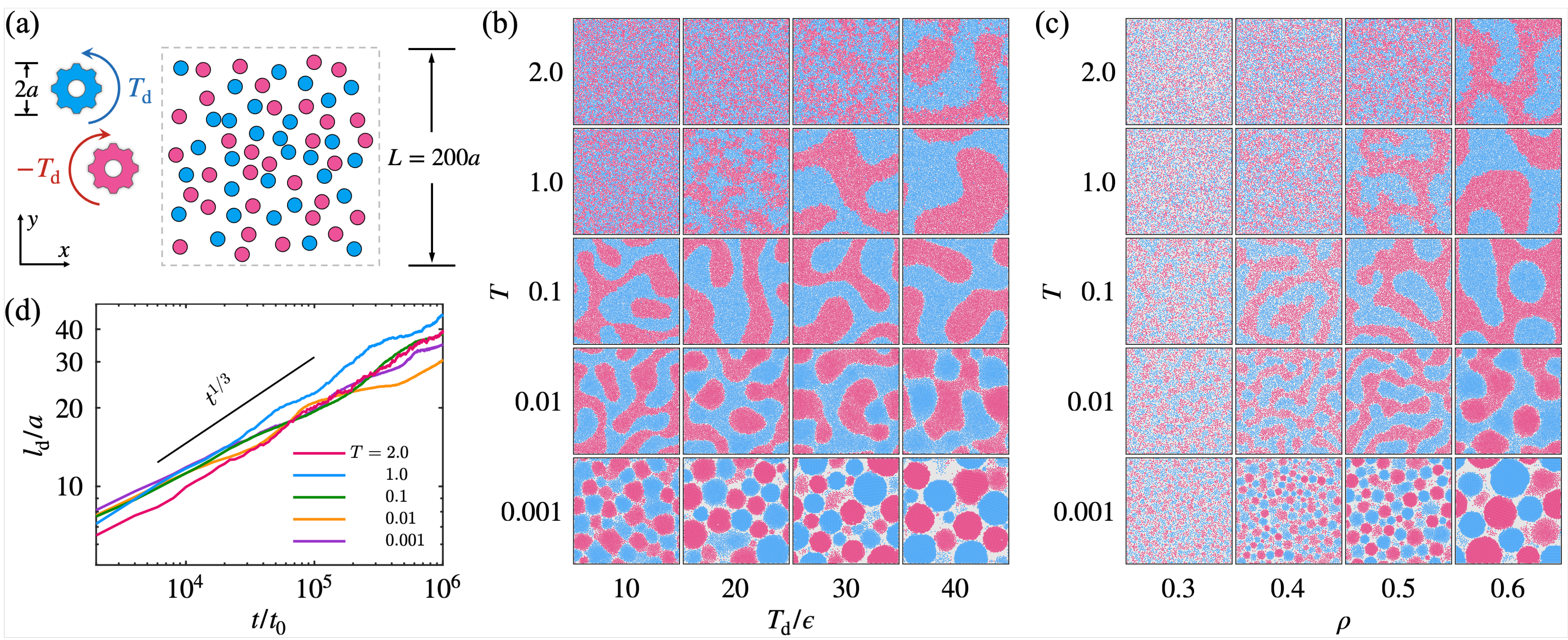}
\caption{
    \label{fig:Figure_1}
    %
    (a) Schematic of the two-dimensional system containing equimolar counterclockwise (CCW, blue) and clockwise (CW, pink) spinners driven by opposite torques $\pm T_\mathrm{d}$.
    The spinner radius is $a$, while the box has size length $L$ and periodic boundaries.
    (b) Representative configurations in the $T$-$T_\mathrm{d}$ plane at a fixed area fraction $\rho = 0.6$.
    (c) Representative configurations in the $T$-$\rho$ plane at $T_\mathrm{d} / \epsilon = 40$. 
    (d) Time evolution of the characteristic size of the phase-separated domains, $l_\mathrm{d}$, at $\rho = 0.6$ and $T_\mathrm{d} / \epsilon = 40$ for different $T$.
    The black line indicates the reference scaling $l_\mathrm{d} \propto t^{1/3}$.
}
\end{figure*}


In this work, we investigate phase separation and collective dynamics in a dry binary mixture of oppositely rotating spinners using particle-based simulations. 
The spinners interact through short-range radial repulsion and tangential contact friction. 
Upon reducing the temperature, the initially homogeneous mixture separates into distinct morphologies featured by labyrinthine and clustered patterns.
Using a microscopic bath-immersion model, we quantify the effective attraction between like-spinning particles and examine its microscopic origin.
By analyzing the spontaneous edge flow-induced contribution to the emergent stress, we identify a mechanical mechanism associated with the transition between these morphologies and the instability of stripe-like states.
These findings highlight the fundamental importance of coupled odd viscosity and edge flow in phase separation and pattern selection in rotationally driven mixtures.


\section{\label{sec:methods}Simulation Methods}


We consider a two-dimensional system of $N$ disk-like particles of radius $a$ and mass $m$ in a square domain with side length $L = 200 a$ and periodic boundary conditions, as illustrated in \figrefp{fig:Figure_1}{a}.
The disks are divided into two equimolar populations driven by constant out-of-plane torques $+T_\mathrm{d}$ and $-T_\mathrm{d}$, producing CCW and CW rotation, respectively.
The particles experience steric repulsion through a Weeks-Chandler-Andersen (WCA) type potential, $U(r) = 4 \epsilon [(2a/r)^{24} - (2a/r)^{12}] + \epsilon$ if $r < 2^{1/12}(2a)$ and $0$ otherwise. 
Here, $\epsilon$ sets the repulsive energy scale and $r$ denotes the center-to-center distance. 
In addition, tangential coupling between translation and rotation is introduced through a rough-disk bounce-back collision rule~\cite{allen1987computer,liu2020oscillating}, which updates the particle velocities and spins upon contact.


The translational and rotational dynamics of particle $i$ are described using the underdamped Langevin equations:
\begin{gather}
    m \dot{\Vec{v}}_i
    =
    \Vec{F}_{\mathrm{p},i}
    -
    \gamma_\mathrm{t} \Vec{v}_i
    +
    \Vec{\xi}_{\mathrm{t},i}
    ,
    \label{eq:force_balance} \\
    I \dot{\omega}_i
    =
    \alpha_i T_\mathrm{d}
    -
    \gamma_\mathrm{r} \omega_i
    +
    \xi_{\mathrm{r},i},
    \label{eq:torque_balance}
\end{gather}
where $\Vec{v}_i$ and $\omega_i$ are the velocity and angular velocity of the particle, respectively, and $\alpha_i=+1$ for CCW spinners and $-1$ for CW spinners.
The force $\Vec{F}_{\mathrm{p},i} = -\sum_{j \ne i} \nabla U ( r_{ij} )$ accounts for pairwise steric repulsion.
The translational and rotational friction coefficients are $\gamma_\mathrm{t} = 100 \sqrt{m \epsilon /a^2}$ and $\gamma_\mathrm{r} = 4 \gamma_\mathrm{t} a^2/3$, respectively, and the moment of inertia is $I = m a^2 /2$.
The stochastic force $\Vec{\xi}_{\mathrm{t},i}$ and torque $\xi_{\mathrm{r},i}$ due to thermal fluctuations are characterized by zero mean and covariance 
\begin{gather}
    \langle 
    \Vec{\xi}_{\mathrm{t},i} (0) \Vec{\xi}_{\mathrm{t},i} (t)^{\mathsf T} 
    \rangle 
    = 
    2 k_\mathrm{B} T \gamma_\mathrm{t} \delta (t) \mathbfsf{I}, 
    \\
    \langle 
    \xi_{\mathrm{r},i} (0) \xi_{\mathrm{r},i} (t) 
    \rangle 
    = 
    2 k_\mathrm{B} T \gamma_\mathrm{r} \delta (t),
\end{gather}
where $k_\mathrm{B}$ is the Boltzmann constant, $T$ is the absolute temperature, $\delta (t)$ represents the Dirac delta function, and $\Tens{I}$ is the identity matrix. 


We set the units of length, energy, and mass by $a$, $\epsilon$, and $m$, respectively. 
Thus, the unit of time is $t_0 = \sqrt{m a^2 / \epsilon}$, while $\epsilon / k_\mathrm{B}$ denotes the unit of temperature.
In simulations, the particle area fraction $\rho$ was varied from $0.3$ ($N \approx 3800$) to $0.6$ ($N \approx 7600$).
For the odd values of $N$, the two populations differ by one particle.
%


\section{Results}


\subsection{Nonequilibrium phase behavior}


The phase behavior of the counter-driven active spinners was systematically investigated as a function of the driving torque $T_\mathrm{d}$, temperature $T$, and particle area density $\rho$.
At $\rho=0.6$, the representative configurations in \figrefp{fig:Figure_1}{b} shows that the mixture is homogeneous at large $T$ and small $T_\mathrm{d}$.
Either lowering $T$ or increasing $T_\mathrm{d}$ promotes the phase separation. 
Particularly, when $T_\mathrm{d}$ increases, a higher transition temperature is obtained, indicating a competition between the rotational activity and thermal mixing.
One can also see that enhanced $T_\mathrm{d}$ leads to larger separated domains, according with previous observations~\cite{nguyen2014emergent}.
At $T_\mathrm{d} = 40$, phase separation persists even at $T=2$, but accompanied by intensified interfacial fluctuations and less distinct phase boundaries. 


In the separated regime, two distinct morphologies emerge, consisting of labyrinthine pattern with fluid-like state and compact rotating clusters with solid-like internal order.
Within the labyrinthine pattern, the opposite spinners self-organize into persistent, directed edge flows that decay exponentially from the phase boundaries (see the SI).
In contrast, the rotating clusters appear at the extremely low temperature ($T = 0.001$) and are characterized by circular crystalline structure. 
They rotate in the same direction as their constituent spinners, with tangential velocities exhibiting a linear radial dependence (see the SI).
This morphological change is reminiscent of cooling-induced ordering in equilibrium systems, although the structures here are maintained under continuous rotational driving.


We next examine the $\rho$-dependence of the phase separation at fixed $T_\mathrm{d} = 40$, as exhibited in \figrefp{fig:Figure_1}{c}.
Increasing $\rho$ facilitates separation into domains of like-rotating particles, consistent with earlier findings~\cite{nguyen2014emergent}. 
Nevertheless, due to thermal fluctuations at the finite temperatures, the mixture remains largely dispersed at low area fractions, in contrast to the frozen state reported for noise-free spinners~\cite{nguyen2014emergent}. 
At $T = 0.001$, rotating clusters are observed over a broad range from $\rho = 0.4$ to $0.6$.
Within such a regime, higher densities lead to larger clusters. 
The persistence of the clustered state contrasts with equilibrium hard-disk ordering, which is governed by packing fraction, and highlights the role of sustained rotational driving in maintaining these structures.


The characteristic domain size $l_\mathrm{d}$ is estimated following the procedure in prior work~\cite{nguyen2014emergent} (also see the SI).
At $T_\mathrm{d} = 40$ and $\rho = 0.6$, \figrefp{fig:Figure_1}{d} shows that $l_\mathrm{d}$ grows over time with $t^{1/3}$ across the temperatures examined, indicating consistent coarsening dynamics across both the labyrinthine patterns (including those with blurred phase boundaries at elevated temperatures) and the rotating clusters. 
Prior work has identified spinodal decomposition as the dominant scenario for phase separation of dry spinner mixtures~\cite{nguyen2014emergent,scholz2018rotating}. 
Our result suggests that such a conclusion is also applicable for the coarsening dynamics of rotating crystals.


\subsection{Effective attraction between like spinners}


The key to phase separation in spinner mixtures lies in the effective attraction between like spinners.
To elucidate the origin of this attraction, we construct a bath-immersion model in which two tagged particles are immersed in a bath of surrounding particles.
The bath-mediated interaction is determined by averaging the force exerted by the bath on the tagged particles, projected along their line of centers.
The resulting force, $F_\mathrm{eff}(r)$, is positive for repulsion and negative for attraction, where $r$ denotes the center-to-center separation.
Direct forces between the tagged particles are excluded from this measurement, allowing us to isolate the bath-mediated contribution.


As an independent structural estimate, we calculate an effective force from the pair distribution function $g_{AA}(r)$.
In equilibrium, the potential of mean force yields
\begin{equation}
    F_\mathrm{g}(r)
    =
    k_\mathrm{B}T
    \frac{\mathrm{d}}{\mathrm{d} r}
    \ln g_{AA}(r).
    \label{eq:g_AA}
\end{equation}
Although this relation is not generally valid as a mechanical force identity in nonequilibrium systems, it provides a useful comparison in the present case.


\begin{figure}[tb]
\includegraphics[width=0.47\textwidth]{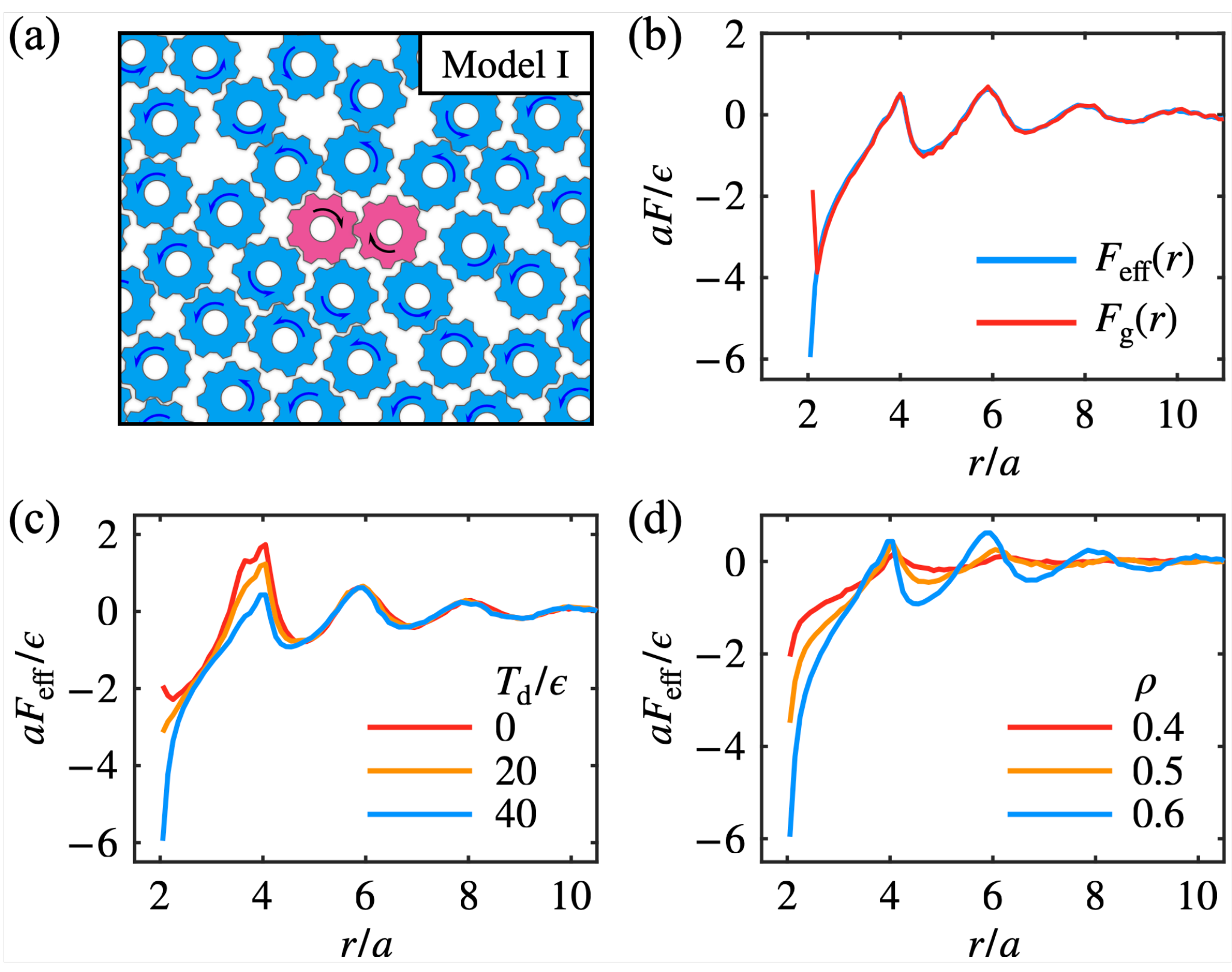}
\caption{
    \label{fig:Figure_2}
    %
    (a) Schematic of bath-immersion Model I, where two CW spinners immersed in a bath of CCW spinners.
    (b) Comparison of the effective force $F_\mathrm{eff}(r)$ measured directly from the bath particles and the force $F_\mathrm{g}(r)$ estimated from the pair distribution function at $\rho = 0.6$ and $T_\mathrm{d} = 40$.
    Positive and negative forces correspond to repulsion and attraction, respectively.
    Dependence of $F_{\mathrm{eff}} (r)$ (c) on  driving torque $T_\mathrm{d}$ at $\rho = 0.6$ and (d) on area fraction $\rho$ at $T_\mathrm{d} = 40$.
    All (b), (c), and (d) are obtained in Model I at $T = 1$.
    }
\end{figure}


\Figrefp{fig:Figure_2}{a} illustrates the bath-immersion Model I, where two CW spinners are immersed in a bath of CCW spinners.
Reversing the rotation directions of both the immersed and bath particles produces an equivalent configuration.
For such a model, \figrefp{fig:Figure_2}{b} shows that $F_\mathrm{g}(r)$ generally agrees with $F_\mathrm{eff}(r)$, implying a similarity in effective force between the active spinner and equilibrium systems.
This observation could be explained by statistical decoupling of the fluctuating (translational) degrees of freedom, which is equilibrium-like in chiral active fluids, from the activated (rotational) degrees of freedom~\cite{han2021fluctuating}.
The discrepancy at $r \rightarrow 2a$ is due to different treatments of direct interparticle repulsion in the two estimates.
We note that in the following analysis, the effective interaction force is characterized by $F_\mathrm{eff}$, averaged over multiple runs with varied initial configurations.


\Figrefps{fig:Figure_2}{c}{d} show that increasing either $T_\mathrm{d}$ or $\rho$ strengthens the effective attraction between like spinners.
Particularly, stronger rotational driving suppresses the first repulsive peak at $r \approx 4a$, indicating that its influence extends beyond the range of near-contact depletion-type attraction.
The enhanced attraction and reduced repulsive barrier may jointly facilitate the approach and aggregation of like spinners.

\begin{figure}[tb]
\includegraphics[width=0.47\textwidth]{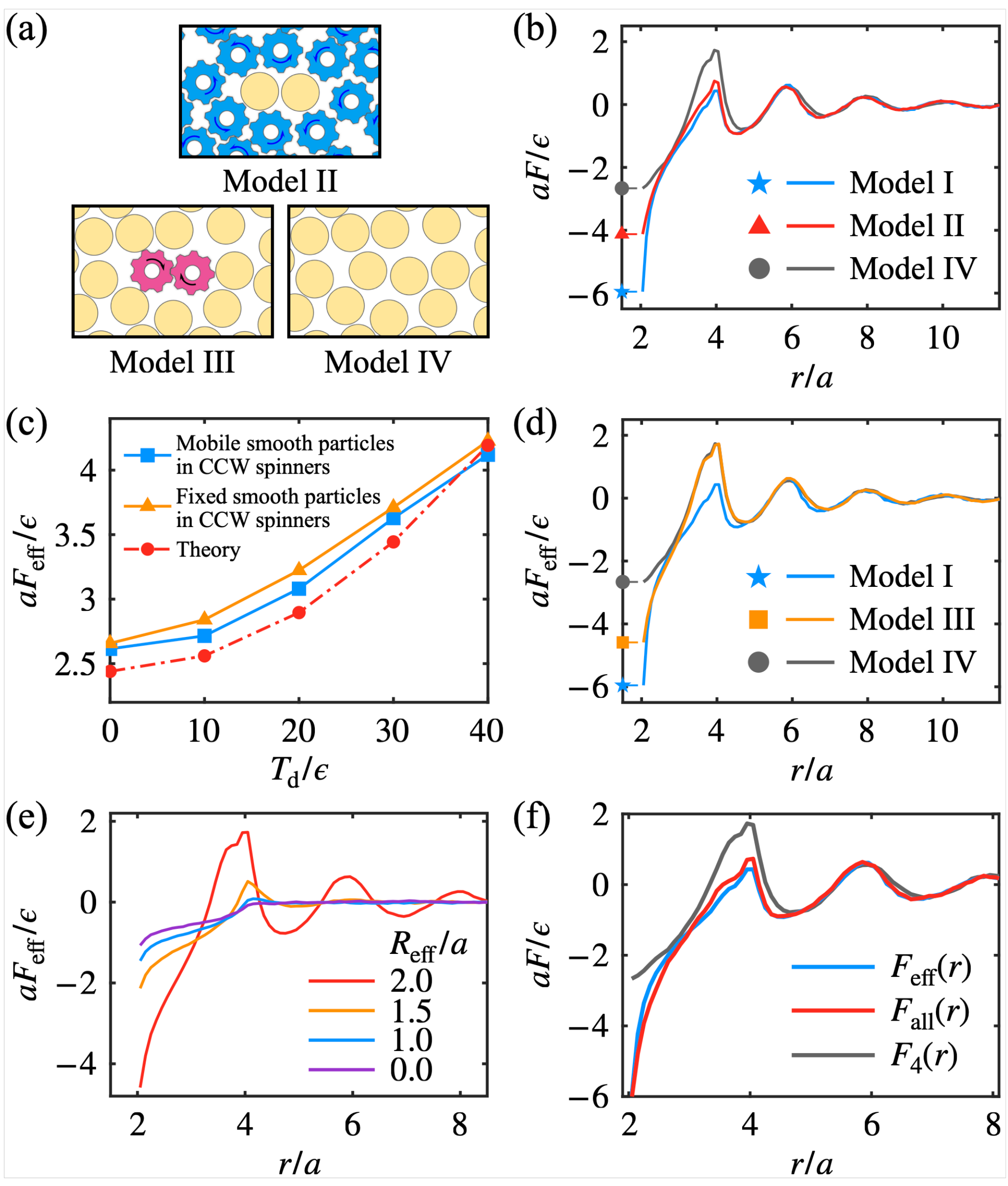}
\caption{
    \label{fig:Figure_3}
    %
    (a) Schematics of three reference bath-immersion Models.
    In Model II, the immersed particles are replaced by smooth passive disks, whereas Model III replaces the active bath with smooth passive disks.
    Model IV consists entirely of smooth passive disks.
    Effective interaction forces $F_{\mathrm{eff}}(r)$ obtained in (b) Model II and (d) Model III.
    The results of Models I and IV are offered for comparison. 
    (c) Theoretical prediction and simulation result of $F_{\mathrm{eff}}(r = 2a)$ as a function of driving torque $T_\mathrm{d}$ for Model II at $\rho = 0.6$. 
    (e) Dependence of $F_{\mathrm{eff}}(r)$ on the effective collision radius of bath particles $R_\mathrm{eff}$ for Model III. 
    (f) Comparison of $F_\mathrm{eff}(r)$, the reconstructed force $F_\mathrm{all}(r)$, and the passive reference $F_\mathrm{4}(r)$.
    All (b), (d), (e), and (f) show for $\rho = 0.6$ and $T_\mathrm{d} = 40$.
    All panels show for $T = 1$.
}
\end{figure}

The origin of the effective attraction is examined by introducing additional three bath-immersion models.
Because collisions between oppositely rotating spinners resemble those between smooth passive particles~\cite{nguyen2014emergent}, we selectively replace either the immersed or bath spinners with smooth passive particles.
As illustrated in \figrefp{fig:Figure_3}{a}, Model II retains the active bath, while Model III retains the immersed rotating pair.
It is noted that replacing immersed spinners with smooth particles preserves the edge flow characteristics of the active bath~\cite{yang2021topologically}.
For comparison, we also consider a control configuration, Model IV, in which both the immersed and bath particles are smooth and passive. 


\Figrefp{fig:Figure_3}{b} compares $F_{\mathrm{eff}}(r)$ obtained from Models I, II, and IV.
Near contact, the effective force in Model II lies between that in Model I and the equilibrium depletion force in the passive reference.
Around the first repulsive maximum at $r \simeq 4a$, Models I and II nearly coincide, both exhibiting a reduced barrier relative to Model IV.
This result suggests that the collective motion of oppositely rotating bath spinners primarily weakens the repulsion at intermediate separations, while also enhancing the near-contact attraction between the immersed like spinners.


The contribution from the spinner bath is further examined using a continuum model for active spinner fluids.
According to the two-dimensional continuum description of spinner fluids~\cite{tsai2005chiral,banerjee2017odd,soni2019odd,yang2021topologically}, the stress tensor $\sigma_{ij}$ is related to the velocity gradient $\partial_i v_j$ through the constitutive relation
\begin{align}
    \sigma_{ij} 
    & =
    -p \delta_{ij} + \eta \left( \partial_i v_j + \partial_j v_i - \delta_{ij} \partial_k v_k \right) 
    +
    \zeta \delta_{ij} \partial_k v_k \notag \\
    &\quad + 
    \eta_\mathrm{R} \epsilon_{ij} (2 \omega - \Omega)
    +
    \eta_\mathrm{o} (\partial_i \epsilon_{jk} v_k  + \epsilon_{ik} \partial_k v_j),
    \label{eq:stress}
\end{align}
where $p$ is the equilibrium isotropic pressure, $\eta$ and $\zeta$ are the shear and bulk viscosities, and $\eta_\mathrm{R}$ and $\eta_\mathrm{o}$ are the rotational and odd viscosities, respectively. 
The intrinsic angular velocity field is denoted by $\omega(\Vec{r},t)$, while $\Omega$ is the flow vorticity and $\epsilon_{ij}$ is the two-dimensional Levi-Civita tensor.


For a smooth passive disk immersed in the spinner fluids, the radial normal stress on its surface becomes~\cite{yang2021topologically}
\begin{equation}
    \sigma_{rr}(R) 
    = 
    -p(\infty) - \eta_\mathrm{o} v_\mathrm{t}(R) R^{-1},
    \label{eq:sigma_rr}
\end{equation}
where $p(\infty)$ denotes the far-field pressure, $v_\mathrm{t}(R)$ is the tangential flow velocity at the obstacle boundary, and $R$ is the obstacle radius. 
The predicted edge flow field around an immersed smooth disk agrees with that measured from simulations (see the SI).
Then, applying Eq.\,\eqref{eq:sigma_rr} and the pair geometry, we theoretically predict the effective attraction between two mobile smooth particles (see details in the SI).
\Figrefp{fig:Figure_3}{c} shows that the prediction align well with the simulation results across different driving torques.
This consistency confirms the origin of the intermediate-range effective attraction from the coupling of odd viscosity with the spontaneous edge flows in bath.


We next examine $F_{\mathrm{eff}}(r)$ in Model III.
As seen in \figrefp{fig:Figure_3}{d}, the corresponding curve lies between those of Models I and IV for $r \rightarrow 2a$ and approaches the result of Model IV for $r \gtrsim 3a$.
The result suggests a near-contact effective attraction between the immersed like spinners.
It can be understood that for two nearly contacting like spinners, their orbital motion compresses surrounding bath particles, whose elastic-like response gives rise to an effective attraction between the spinners. 
Consistent with this mechanism, \figrefp{fig:Figure_3}{e} shows that reducing the effective collision radius $R_\mathrm{eff}$ of the bath smooth particles (hence environmental elasticity) strongly weakens the attraction.
A weak residual attraction at $R_\mathrm{eff} = 0$ is attributed to an entropic depletion effect analogous to the Asakura–Oosawa mechanism of ideal additive depletant~\cite{asakura1954interaction}.


We denote the interactive forces measured in Models II and III by $F_\mathrm{2}(r)$ and $F_\mathrm{3}(r)$, respectively, and use the passive reference force $F_\mathrm{4}(r)$ from Model IV.
Assuming that the activity-induced contributions are additive, the total attractive force $F_\mathrm{all}(r)$ reads
\begin{equation}
    F_\mathrm{all}(r) 
    = 
    F_\mathrm{4}(r) 
    + 
    [F_2(r) - F_\mathrm{4}(r)]
    +
    [F_3(r) - F_\mathrm{4}(r)].
    \label{eq:total_attraction}
\end{equation}
As shown in \figrefp{fig:Figure_3}{f} and SI, $F_\mathrm{all}(r)$ closely reproduces the directly measured $F_\mathrm{eff}(r)$ at $T = 1$ and $\rho = 0.6$ for various $T_\mathrm{d}$.
This result confirms the two contributions to the effective attraction between immersed like spinners, one associated with the edge flow of the active bath and the other with co-rotation-induced bath compression.


Notice that the attraction mechanisms identified in the current work differ from those proposed previously. 
Nguyen et al.~\cite{nguyen2014emergent} reported that contacting like spinners develop temporary adhesion through surface gear teeth, inducing mutual rotation and attraction. 
In contrast, our disks lack geometric interlocking and rotationally couple through tangential frictions.
Moreover, Aragones et al.~\cite{aragones2016elasticity} reported that when spinners were immersed in dense solutions of passive particles and fluid, like spinners developed attraction while opposite spinners repel.
This hydrodynamic mechanism is explicitly excluded in our system, which contains no fluid or passive particles.


\begin{figure}[tb]
\includegraphics[width=0.47\textwidth]{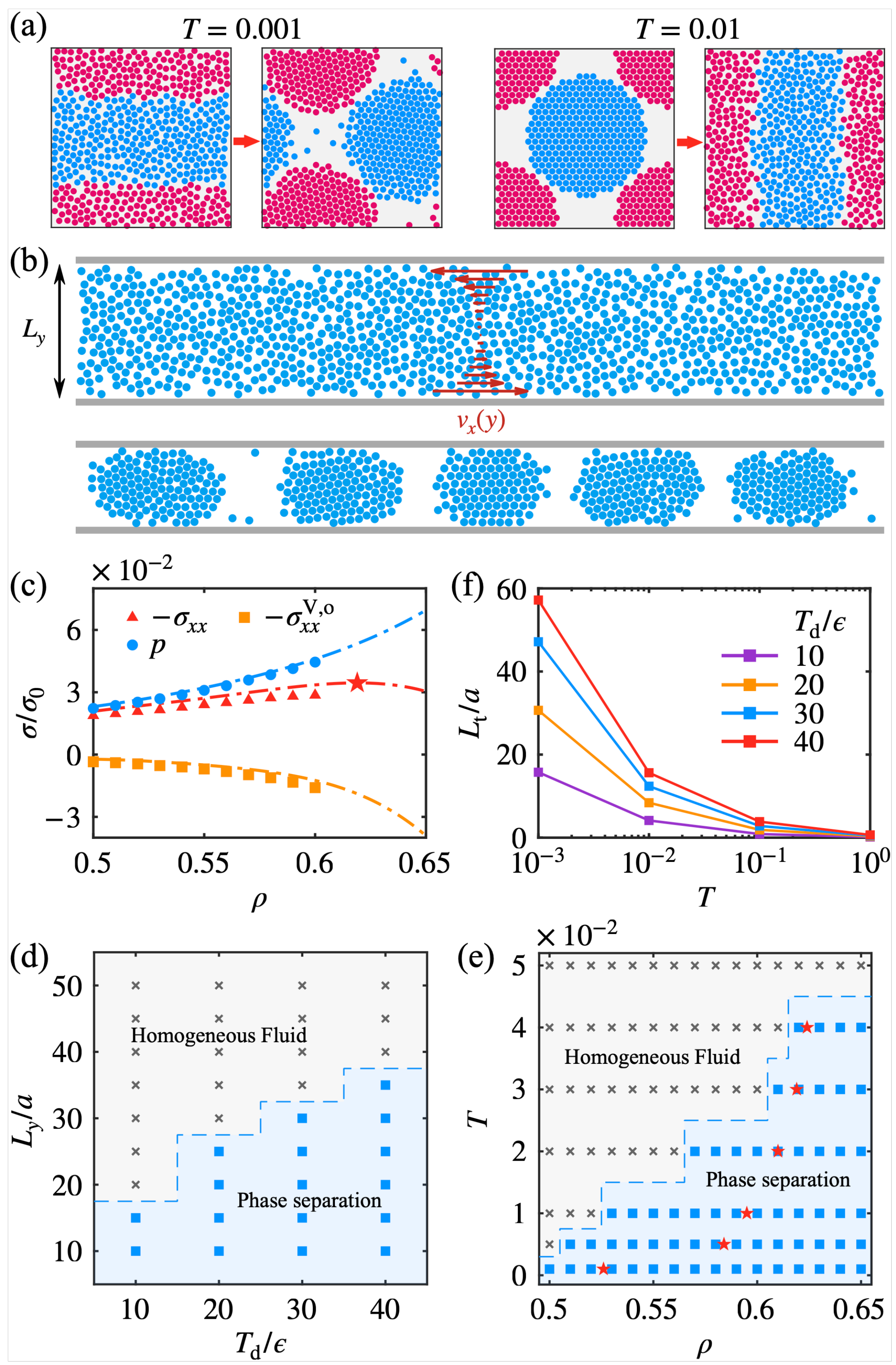}
\caption{
    \label{fig:Figure_4}
    %
    (a) Representative configuration transitions of binary spinner mixtures at the driving torque $T_\mathrm{d} = 40$ for various temperatures. 
    (b) Representative configurations of a single-component CCW spinner fluid confined between two smooth parallel walls, showing the instability when the channel width $L_y$ shrinks from $30 a$ (upper) to $20 a$ (bottom).  
    Here, the temperature $T = 0.001$, density $\rho = 0.5$, and driving torque $T_\mathrm{d} = 40$. 
    (c) Density dependence of the isotropic pressure $p$ (blue circles), the odd-viscous stress $\sigma^\mathrm{V,o}_{xx}$ (yellow squares), and the longitudinal effective pressure $p_\mathrm{eff}$ (red triangles) at $T = 0.03$. 
    The dot-dashed curves show the corresponding theoretical estimates.
    The red pentagram marks the maximum of $p_\mathrm{eff}$.
    State diagrams (d) in the $T_\mathrm{d}$-$L_y$ plane at $T = 0.001$ and $\rho = 0.55$ and (e) in the $T$-$\rho$ plane at $L_y = 20 a$ and $T_\mathrm{d} / \epsilon = 40$. 
    In (d) and (e), crosses and squares denote homogeneous and phase-separated states, respectively, while dashed boundaries guide the eye.
    (f) Temperature-dependence of the boundary-flow advection distance during the time required for a spinner to diffuse one particle diameter, at $\rho = 0.6$ for various $T_\mathrm{d}$.
}
\end{figure}


\subsection{Odd viscosity-induced spontaneous clustering}


When temperature lowers, the phase-separated spinner mixtures experience a morphological transition from fluid-like labyrinthine patterns to rotating crystalline clusters.
In the labyrinthine state, like spinners typically aggregate into single-phase domains characterized by interconnected channels with curved interfaces [see \figrefps{fig:Figure_1}{b}{c}]. 
To investigate the dependence of stability of the domain channels on temperature, we performed additional simulations based on smaller systems and the assumption of straight interfaces.


\Figrefp{fig:Figure_4}{a} displays that upon cooling from $T = 0.01$ to $0.001$ at fixed $T_\mathrm{d} = 40$, the domain channels break into rotating crystalline clusters separated by finite voids.
Restoring $T$ to $0.01$ can recover the continuous-channel morphology.
The result indicates that the interfacial curvature is not essential for channel breakup and that the final morphology is independent of the initial configuration.
A similar transition has been observed in spinner mixtures with hydrodynamic interactions~\cite{yeo2015collective}, suggesting that this behavior may be common to various active spinner systems.


Within a domain channel, rotational activity generates oppositely directed edge flows along the upper and lower interfaces, which decay toward the channel interior.
The resulting velocity gradients produce local shear and associated odd normal stresses, even when the two edge flows remain spatially separated~\cite{ding2024odd}.
According to Eq.\,\eqref{eq:stress}, a shear flow $v_x(y)$ gives rise to anisotropic normal stresses (or odd stress) $\sigma^\mathrm{V,o}_{xx} = \eta_\mathrm{o} \partial_y v_x$ and $\sigma^\mathrm{V,o}_{yy} = -\eta_\mathrm{o} \partial_y v_x$.
For $T_\mathrm{d} > 0$, both $\eta_\mathrm{o}$ and $\partial_y v_x$ are negative, so that $\sigma^\mathrm{V,o}_{xx}$ and $\sigma^\mathrm{V,o}_{yy}$ contribute to effective attraction and repulsion, respectively. 
The odd-viscous stress thus reduces the longitudinal effective pressure, defined as
\begin{equation}
    p_\mathrm{eff} 
    = 
    -\sigma_{xx} 
    = 
    p - \eta_\mathrm{o} \partial_y v_x.
    \label{eq:effective_pressure}
\end{equation}


In Eq.\,\eqref{eq:effective_pressure}, $p$ and $\eta_\mathrm{o}$ can be computed for various $\rho$ from independent simulations with pure CW or CCW spinners, where phase separation is absent~\cite{ding2024odd}.
When the edge flows do not cross the channel, its effect on $p_\mathrm{eff}$ is mainly localized near the interfaces.
As the channel narrows, the two edge flows begin to combine, extending the self-generated shear into the channel interior and allowing odd-viscous stresses to affect a larger portion of the fluid.
This behavior suggests that channel width $L_y$ may play a crucial role in morphological stability.


To test the speculated scenario above, we consider a single-component fluid of CCW spinners that is confined between two smooth parallel walls separated by $L_y$, with periodic boundary conditions along the channel [see \figrefp{fig:Figure_4}{b}].
The spinners spontaneously generates counter-propagating edge flows along the two walls (following the red arrows), which decay exponentially into the bulk.
When $L_y$ decreases below a critical value, the two edge flows produce a penetrative shear flow across the channel.
In this case, the homogeneous spinner fluid becomes unstable and breaks into separated rotating clusters, demonstrating that the narrowing of labyrinthine channels can trigger their breakup through self-generated shear.


By fitting a linear profile to the combined edge flows, we estimate the shear rate and then $p_\mathrm{eff}$ (see details in the SI).
\Figrefp{fig:Figure_4}{c} shows that $p$ increases with $\rho$, while the odd-viscous correction to the longitudinal pressure, $-\sigma^\mathrm{V,o}_{xx}$, becomes increasingly negative for large $\rho$.
Their competition yields a nonmonotonic effective pressure $p_\mathrm{eff}(\rho)$, which reaches a maximum at $\rho^\ast$ (red pentagram).
Beyond this maximum, $\partial p_\mathrm{eff} / \partial \rho < 0$, where a minor density deviation from the mean $\rho$ triggers a spinodal decomposition.
By comparing the theoretical predictions with the pressure and odd-viscous stress measured in the simulations of homogeneous spinner fluid regime, a good agreement is also observed.


\Figrefp{fig:Figure_4}{d} shows the dependence of the confined fluid morphology on $T_\mathrm{d}$ and $L_y$ at $T=0.001$ and $\rho=0.55$.
The critical channel width for breakup increases with driving torque, indicating that stronger rotational activity destabilizes wider channels.
Notice that such a instability is induced by phase separation under self-shearing, in analogy to externally sheared active spinner fluids~\cite{zhao2021emergent,ding2024odd}.
Similar to the formation of rotating crystalline clusters from labyrinthine patterns in the spinner mixture, the confined single-component fluid separates into rotating dense clusters and dilute regions.


We further map the confined fluid states in the $T$-$\rho$ plane for the condition of $L_y = 20a$ and $T_\mathrm{d} = 40$ [see \figrefp{fig:Figure_4}{e}].
Phase separation is favored by lower temperatures and higher densities, with the onset density increasing as $T$ rises.
The red pentagrams mark the spinodal-like instability thresholds $p^\ast$ predicted by the continuum hydrodynamic theory. 
The onset of phase separation in simulations occurs at somewhat lower densities, possibly reflecting binodal-like coexistence preceding the loss of mechanical stability of the homogeneous fluid~\cite{ding2024odd}.
This distinction may account for the discrepancy between the theoretical prediction and the simulated phase boundary.


Experimentally, Soni et al.~\cite{soni2019odd} observed the breakup of thin strips of a single-component attractive spinner fluid, where counter-propagating edge flows couple fluctuations of the two free surfaces and drive an interfacial instability.
Their linear stability analysis predicts this instability even in the absence of odd viscosity.
Such interfacial fluctuations may also contribute to the breakup of labyrinthine channels in our binary mixtures.
Nevertheless, in our single-component fluid confined by rigid walls, the free-surface fluctuations are absent.
The combined effect of self-generated shear and odd viscosity is thus expected to be a dominant mechanism for rotating cluster formation in our spinner mixture.


We emphasize that geometric confinement is crucial for cluster stability. 
Once rotating clusters form, spinners circulate along their boundaries, while thermal diffusion tends to disperse spinners into the surrounding voids.
We characterize this competition by the distance traveled along the boundary flow during the time required for a particle to diffuse one diameter.
As exhibited in \figrefp{fig:Figure_4}{f}, this distance, $L_\mathrm{t}$, increases as temperature decreases or as driving torque strengthens, indicating that boundary advection becomes increasingly important relative to diffusion.
When the advective distance becomes comparable to the width of the intervening voids, boundary spinners can be repeatedly squeezed inward by the surrounding confinement before diffusing away, helping maintain the rotating crystalline clusters.
In narrow channels, the walls restrict transverse motion, whereas in binary mixtures, contacts between neighboring clusters provide a similar geometrical constraint.
Without such confinement, thermal diffusion can eventually disperse the clusters.


\section{Conclusion}


In this work, we investigate binary mixtures of oppositely driven spinners using dry particle-based simulations and continuum theory of chiral active fluid.
Increasing either the particle density or driving torque promotes the transition from a homogeneous mixture to a phase-separated state, whereas thermal fluctuations suppress it.
The key to the phase separation lies in the effective attraction between like spinners.
We quantitatively elucidate that such an attraction consists of a intermediate-range component, which is induced by coupled odd viscosity and boundary flows of oppositely rotating bath spinners, and a near-contact component, which is induced by pairwise co-rotation of the like spinners in an elastic-like environment.


Moreover, even within the phase-separated states, decreasing temperature leads to a morphological transition from labyrinthine patterns to rotating clusters. 
We demonstrate that such a transition is governed by a self-shearing-induced instability in stripe-type active spinner fluids, where edge flows and odd viscosity play a fundamental role.
Our findings establish edge flows and odd viscosity as key ingredients in the phase transition and morphological organization of dry chiral active matter.
They suggest a distinct paradigm for rotation-induced phase separation, enriching the field of motility-induced phase separation.


\bigskip
\noindent\textit{Note added.}
After completing this work, we became aware of a recent preprint by Wu et al.~\cite{wu2026odd}, which investigates chirality demixing in binary spinner mixtures using a two-fluid continuum theory with cross parity-violating viscosities. 
Our work instead focuses on the microscopic origins of effective attractions between like spinners and the mechanisms governing temperature-dependent morphological transitions.


\begin{acknowledgments}

The work was supported by the National Key Research and Development Program of China (Grant No. 2022YFA1405002), the National Natural Science Foundation of China (Nos.\,T2325027, 12274448, 12325405, T2221001, 12304247, 12504241, and 12374205), and the Shandong Provincial Natural Science Foundation (Grant No.\,ZR2024YQ017).

\end{acknowledgments}



\bibliography{library}

\end{document}